\documentclass[aps,prl,reprint,amsmath,amssymb,longbibliography]{revtex4-2}

\usepackage{graphicx}
\usepackage{bm}
\usepackage{hyperref}

\begin{document}
\title{Dynamical Reciprocity Links Mechanical and Motility Responses \\ in Ideal Active Baths}
\author{Chul-Ung Woo}
\affiliation{Department of Theoretical Physics and Center for Biophysics, Saarland University, Saarbr\"ucken, Germany}

\author{Heiko Rieger}
\affiliation{Department of Theoretical Physics and Center for Biophysics, Saarland University, Saarbr\"ucken, Germany}

\begin{abstract}
Mechanical forcing and motility modulation redistribute active particles through distinct mechanisms, yet both can induce local propulsion imbalance and density accumulation. 
We establish an exact dynamical reciprocity between the density response to motility modulation and the longitudinal propulsion-moment response to mechanical forcing in homogeneous ideal active baths. 
This reciprocity follows from stationarity of the propulsion process and the common displacement dynamics, without requiring detailed balance or Markovianity. 
Together with particle conservation, this reciprocity establishes a quantitative link between mechanical power transfer and motility-induced particle transport. 
In this framework, the self-intermediate scattering function determines the entire density–propulsion response matrix and the spontaneous fluctuation spectra.
For thermal translational diffusion, the violation of the equilibrium fluctuation–dissipation theorem is directly proportional to either crossed response.
Exact results and simulations for one-dimensional run-and-tumble and two-dimensional active Brownian particles confirm the response relations.
\end{abstract}

\maketitle

\textit{Introduction. ---}
Active particles sustain their motion through continuous energy consumption~\cite{Ramaswamy2010Mechanics} and can exhibit responses with no equilibrium counterpart~\cite{OByrne2022Time,Granek2024Colloquium,Cates2015Motility,Fodor2016How,Burkholder2019Fluctuation}.
Mechanical confinement can induce accumulation away from potential minima~\cite{Bechinger2016Active,Solon2015Active,Takatori2016Acoustic,Wagner2017Steady,Dhar2019Run,Kafri2026How} and local polarization without aligning torques~\cite{Enculescu2011Active,Hermann2020Active}.
Active baths can also exhibit negative drag on immersed probes, enabling mechanical power extraction or spontaneous probe motion~\cite{Foffano2012Colloids,Granek2022Anomalous,Kim2024Symmetry,Knippenberg2025Negative,Pei2026Transfer,Woo2026Trajectory,Woo2026Probe}.
Spatial variations in propulsion speed alone can induce density accumulation and polarization~\cite{Tailleur2008Statistical,Auschra2021Polarization,Soker2021How,Auschra2021Density}, and traveling motility waves can drive particles along or against the direction of wave propagation~\cite{Geiseler2016Chemotaxis,Maggi2018Currents,Merlitz2018Linear,Topfer2026Delay}.
Despite their distinct mechanisms, mechanical forcing and motility modulation both couple density and propulsion fields, raising the question of whether their responses obey common dynamical relations.

Linear-response theory provides a natural framework for addressing this question by relating responses to correlations of unperturbed dynamics~\cite{Baiesi2013Update,Baiesi2009Fluctuations}, from Kubo's equilibrium formulation~\cite{Kubo1957Statistical,Kubo1966Fluctuation} to Agarwal-type relations for nonequilibrium steady states~\cite{Agarwal1972Fluctuation,Seifert2010Fluctuation}.
Linear-response studies in active matter have addressed spatially varying and time-dependent motility~\cite{Sharma2017Brownian,Merlitz2018Linear} and mechanical forcing~\cite{DalCengio2019Linear}, while response theory has also been applied to the control of active systems~\cite{Davis2024Active}.
In ideal active baths, trajectory--response relations connect the mechanical density response and the force on a moving probe to free-particle displacement statistics~\cite{Woo2026Trajectory,Woo2026Probe}.

Beyond the response to an individual perturbation, reciprocity constrains the crossed responses associated with interchanged perturbation and observation channels.
Traditionally, Onsager's reciprocal relations express this symmetry for transport coefficients near equilibrium~\cite{Onsager1931ReciprocalI}.
At equilibrium, microscopic reversibility also implies dynamical reciprocity between frequency-dependent cross susceptibilities~\cite{Kubo1957Statistical}.
Beyond equilibrium, reciprocal relations have been established for selected transport coefficients in irreversible and driven systems~\cite{Gabrielli1996Onsager,Wang2022Numerical}, as well as for particular observables and perturbations in nonequilibrium stochastic dynamics~\cite{Maes2006Time,Maes2010On}.
Frequency-resolved reciprocal relations have also been obtained for violations of fluctuation--response relations in driven Langevin systems~\cite{Kasuga2023Nonintegral}.

\begin{figure*}[t]
\centering
\includegraphics[width=\textwidth]{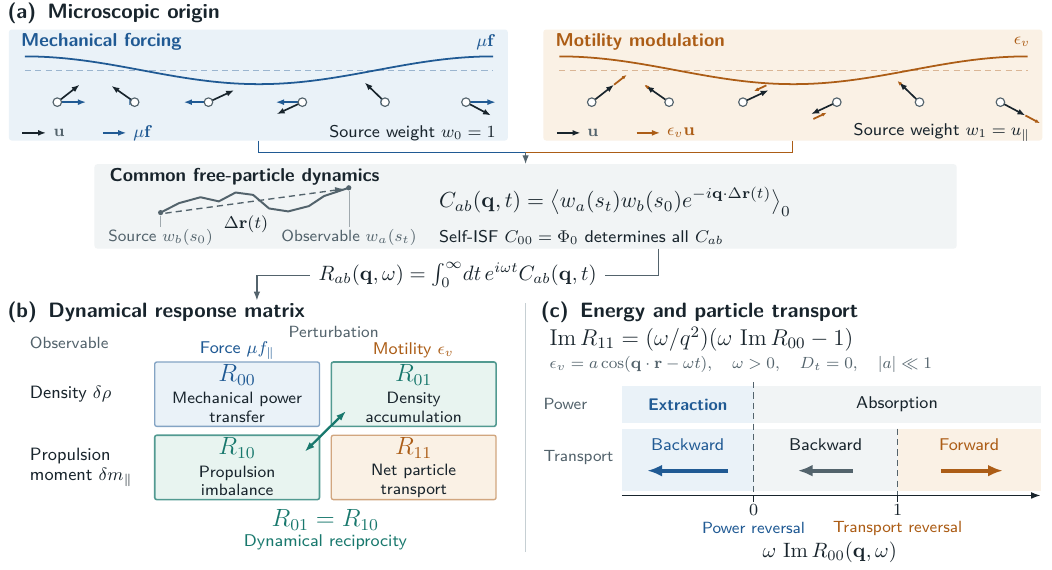}
\caption{\label{fig:structure}Structure and physical implications of the dynamical response in an ideal active bath.
(a) Mechanical forcing adds a drift to each particle, while motility modulation changes its propulsion speed. The two perturbations generate different source weights but share the free-particle displacement statistics.
(b) The resulting response matrix links density and propulsion-moment responses, with reciprocal crossed kernels $R_{01}=R_{10}$.
(c) For weak traveling waves at positive frequency and $D_t=0$, the reversal of mechanical power transfer occurs at $\omega\operatorname{Im}R_{00}=0$, whereas the reversal of particle transport under motility modulation occurs at $\omega\operatorname{Im}R_{00}=1$. }
\end{figure*}

Here, we establish an exact dynamical reciprocity between the density response to motility modulation and the longitudinal propulsion-moment response to mechanical forcing in homogeneous ideal active baths.
This symmetry follows from stationary displacement statistics, without requiring detailed balance or Markovianity.
Moreover, the self-intermediate scattering function (self-ISF) determines the full $2\times2$ response matrix and spontaneous fluctuation spectra.
Reciprocity and particle conservation link mechanical power transfer to motility-induced particle transport [Fig.~\ref{fig:structure}].
For thermal translational diffusion, the violation of the equilibrium fluctuation--dissipation theorem is directly proportional to either crossed response.

\textit{Mechanical forcing and motility modulation. ---}
Consider independent active particles in $d$ dimensions whose positions $\mathbf r$ evolve according to
\begin{equation}
    \dot{\mathbf r}
    = [1+\epsilon_v(\mathbf r,t)]\mathbf u(s_t)
    + \mu\mathbf f(\mathbf r,t)
    + \sqrt{2D_t}\,\boldsymbol\eta(t).
    \label{eq:langevin}
\end{equation}
Here, $s_t$ is the internal propulsion state of the particle, $\mathbf u(s_t)$ is its propulsion velocity, $\mu$ is the mobility, and $D_t$ is the translational diffusivity.
The Gaussian white noise $\boldsymbol\eta(t)$ has zero mean and covariance $\langle\eta_i(t)\eta_j(t')\rangle=\delta_{ij}\delta(t-t')$.
The mechanical force $\mathbf f$ adds a drift velocity, whereas the motility modulation $\epsilon_v$ changes the propulsion speed [Fig.~\ref{fig:structure}(a)].
Neither perturbation alters the internal propulsion dynamics.

A spatially varying mechanical force changes how particles with different propulsion directions enter and leave a region, generating a local propulsion imbalance without directly aligning the particles~\cite{Enculescu2011Active,Wagner2017Steady,Hermann2020Active}.
A motility landscape, in contrast, redistributes particles through spatial variations of their propulsion speed, which can lead to accumulation in regions of reduced motility~\cite{Sharma2017Brownian,Auschra2021Polarization}.
We characterize these effects by the density $\rho(\mathbf r,t)=\int ds\,P(\mathbf r,s,t)$ and the propulsion moment $\mathbf m(\mathbf r,t)=\int ds\,\mathbf u(s)P(\mathbf r,s,t)$, where $P$ is the position--state distribution.
The propulsion contribution to the particle current is $(1+\epsilon_v)\mathbf m$.
For discrete propulsion states, the integrals over $s$ are understood as sums.

We first consider Markovian propulsion with forward generator $\mathcal L_s$.
The homogeneous reference state is $P_0=\rho_0\pi(s)$, where $\rho_0$ is the mean number density and $\pi(s)$ is the normalized stationary distribution of the internal process, satisfying $\mathcal L_s\pi=0$.
Throughout, $\langle\cdot\rangle_0$ denotes an average over unperturbed stationary propulsion trajectories and translational noise.
We consider an unpolarized reference state with $\langle\mathbf u\rangle_0=0$.
We use $X_{\mathbf q}(t)=\int d^dr\,e^{-i\mathbf q\cdot\mathbf r}X(\mathbf r,t)$ and $X_{\mathbf q}(\omega)=\int_{-\infty}^{\infty}dt\,e^{i\omega t}X_{\mathbf q}(t)$.
Let $q=|\mathbf q|$ and $\hat{\mathbf q}=\mathbf q/q$, with $u_\parallel=\hat{\mathbf q}\cdot\mathbf u$ and similarly for $f_\parallel$ and $m_\parallel$.

In the absence of translational diffusion, $D_t=0$, the continuity equation for mechanical forcing alone, $\partial_t\rho=-\nabla\cdot(\mathbf m+\mu\rho\mathbf f)$, requires the longitudinal propulsion current to compensate the force-induced drift.
A static motility landscape instead admits a stationary distribution proportional to $\pi(s)/[1+\epsilon_v(\mathbf r)]$, with the local density inversely proportional to the local propulsion speed~\cite{Tailleur2008Statistical}.
Denoting deviations from the homogeneous reference state by $\delta\rho$ and $\delta\mathbf m$, the linear static responses of spatially nonuniform Fourier modes are
\begin{equation}
    \begin{aligned}
        \delta m_{\parallel,\mathbf q}(0)&=-\mu\rho_0 f_{\parallel,\mathbf q}(0),\\
        \delta\rho_{\mathbf q}(0)&=-\rho_0\epsilon_{v,\mathbf q}(0),
    \end{aligned}
    \label{eq:static_responses}
\end{equation}
where the argument $0$ denotes the static Fourier amplitude, the first relation refers to mechanical forcing, and the second to motility modulation.
The corresponding propulsion moment vanishes for static motility modulation.
Thus, force-induced propulsion imbalance and motility-induced accumulation have identical normalized static response amplitudes, despite arising from different physical mechanisms.
The question is whether this equality of static response coefficients after mobility normalization extends to time-dependent perturbations.

\textit{Trajectory--response relations and dynamical reciprocity. ---}
The density and propulsion-moment responses to the two perturbations at nonzero wave vector can be organized into a matrix,
\begin{equation}
    \begin{pmatrix}
        \delta\rho_{\mathbf q}(\omega)\\
        \delta m_{\parallel,\mathbf q}(\omega)
    \end{pmatrix}
    =-iq\rho_0\mathbf R(\mathbf q,\omega)
    \begin{pmatrix}
        \mu f_{\parallel,\mathbf q}(\omega)\\
        \epsilon_{v,\mathbf q}(\omega)
    \end{pmatrix},
    \label{eq:response_matrix}
\end{equation}
where $R_{ab}(\mathbf q,\omega)$ are the elements of $\mathbf R(\mathbf q,\omega)$.
The first index $a=0,1$ labels the density and longitudinal propulsion-moment observables, while the second index $b=0,1$ labels mechanical forcing and motility modulation.
The crossed kernels $R_{01}$ and $R_{10}$ describe motility-induced density accumulation and force-induced propulsion imbalance, respectively.

Following the approach of Refs.~\cite{Woo2026Trajectory,Woo2026Probe}, we linearize the Fokker--Planck equation for $\delta P=P-P_0$,
\begin{align}
    (\partial_t-\mathcal L_{\mathbf q})\delta P_{\mathbf q}(t)
    =-iq\rho_0\pi(s)\big[\mu f_{\parallel,\mathbf q}(t)
    +\epsilon_{v,\mathbf q}(t)u_\parallel(s)\big],
    \label{eq:linearized_fp}
\end{align}
where $\mathcal L_{\mathbf q}=\mathcal L_s-D_tq^2-iqu_\parallel$ is the unperturbed Fourier-space generator [see Sec.~I of the Supplemental Material (SM)~\cite{sm}].
Mechanical forcing and motility modulation generate sources proportional to $\pi(s)$ and $u_\parallel(s)\pi(s)$, respectively, which subsequently evolve under the same free-particle dynamics [Fig.~\ref{fig:structure}(a)].

The internal-state weights of the mechanical and motility sources in Eq.~\eqref{eq:linearized_fp}, $w_0(s)=1$ and $w_1(s)=u_\parallel(s)$, also define the density and longitudinal propulsion-moment observables, respectively.
In the Kubo--Agarwal formulation, the perturbation source is propagated by the unperturbed dynamics and projected onto the observable~\cite{Agarwal1972Fluctuation,Baiesi2013Update}.
Writing $\Delta\mathbf r(t)=\mathbf r(t)-\mathbf r(0)$ for the unperturbed displacement, the response kernels and their one-sided Fourier transforms are 
\begin{align}
    C_{ab}(\mathbf q,t)
    &=\int ds\,w_a(s)\left[e^{t\mathcal L_{\mathbf q}}(w_b\pi)\right](s)
    \nonumber\\
    &=\left\langle w_a(s_t)w_b(s_0)e^{-i\mathbf q\cdot\Delta\mathbf r(t)}\right\rangle_0,\\
    R_{ab}(\mathbf q,\omega)
    &=\int_0^\infty dt\,e^{i\omega t}C_{ab}(\mathbf q,t).
    \label{eq:trajectory_response}
\end{align}
The Fourier phase in $C_{ab}$ arises from Fourier transforming the free-particle transition probability between the initial perturbation and the final observation, and $s_0$ is sampled from $\pi(s)$.

In $C_{01}$, the displacement phase is weighted by the initial longitudinal propulsion velocity, whereas in $C_{10}$ it is weighted by the final one.
These correlations are connected because the same propulsion velocity generates the active displacement, $\Delta\mathbf r_{\mathrm a}(t_0,t_1)=\int_{t_0}^{t_1}d\tau\,\mathbf u(s_\tau)$.
Its characteristic function $\varphi_{\mathrm a}(\mathbf q;t_0,t_1)=\langle e^{-i\mathbf q\cdot\Delta\mathbf r_{\mathrm a}(t_0,t_1)}\rangle_0$ determines the free-particle self-ISF,
\begin{equation}
    \Phi_0(\mathbf q,t)=\langle e^{-i\mathbf q\cdot\Delta\mathbf r(t)}\rangle_0=e^{-D_tq^2t}\varphi_{\mathrm a}(\mathbf q;0,t).
    \label{eq:phi}
\end{equation}
By stationarity, $\varphi_{\mathrm a}$ depends only on $t=t_1-t_0$, so $\partial_{t_0}\varphi_{\mathrm a}=-\partial_{t_1}\varphi_{\mathrm a}$.
Differentiation with respect to $t_0$ and $t_1$ inserts the factors $+iqu_\parallel(s_{t_0})$ and $-iqu_\parallel(s_{t_1})$, respectively, into the characteristic function.

Including the independent translational diffusion, this gives
\begin{equation}
    C_{01}(\mathbf q,t)=C_{10}(\mathbf q,t)
    =-\frac{1}{iq}(\partial_t+D_tq^2)\Phi_0(\mathbf q,t).
    \label{eq:crossed_identity}
\end{equation}
The kernel identity establishes an exact dynamical reciprocity [Fig.~\ref{fig:structure}(b)], $R_{01}(\mathbf q,\omega)=R_{10}(\mathbf q,\omega)$.
The density response to motility modulation and the propulsion-moment response to mechanical forcing thus share the same amplitude and phase after mobility normalization.

The density kernel is simply $C_{00}=\Phi_0$, while differentiating both endpoints inserts $q^2u_\parallel(s_{t_0})u_\parallel(s_{t_1})$.
Using $\partial_{t_1}\partial_{t_0}\varphi_{\mathrm a}=-\partial_t^2\varphi_{\mathrm a}$ gives $C_{11}=-q^{-2}(\partial_t+D_tq^2)^2\Phi_0$.
Introducing the one-sided Fourier transform of the self-ISF,
\begin{equation}
    \mathcal G(\mathbf q,\omega)
    =\int_0^\infty dt\,e^{i\omega t}\Phi_0(\mathbf q,t),
    \label{eq:ISF_transform}
\end{equation}
and setting $\sigma_q=D_tq^2-i\omega$, integration by parts using $\Phi_0(\mathbf q,0)=1$ and $\langle u_\parallel\rangle_0=0$ gives the complete response matrix,
\begin{equation}
    \mathbf R(\mathbf q,\omega)=
    \begin{pmatrix}
        \mathcal G &
        \dfrac{1-\sigma_q\mathcal G}{iq}\\[6pt]
        \dfrac{1-\sigma_q\mathcal G}{iq} &
        \dfrac{\sigma_q(1-\sigma_q\mathcal G)}{q^2}
    \end{pmatrix}.
    \label{eq:complete_response}
\end{equation}
The full density--propulsion response matrix is thus determined by a single independent response function, the mechanical density response $R_{00}$.
This result also holds for stationary non-Markovian propulsion (SM~\cite{sm}, Sec.~II). 
For Markovian propulsion, suitable polar-field perturbations~\cite{Hancock2015Effect} reproduce the motility responses by source matching (SM~\cite{sm}, Sec.~IV).

\textit{Physical implications of the response matrix. ---}
The diagonal density kernel $R_{00}$ governs mechanical power transfer.
For a traveling longitudinal force $f_\parallel=F\cos(\mathbf q\cdot\mathbf r-\omega t)$ generated by a potential $U$ with $\mathbf f=-\nabla U$, the mean mechanical power extracted per particle is, to leading order,
\begin{equation}
    -\overline{\langle\partial_t U\rangle}
    =-\frac{\mu F^2\omega}{2}\operatorname{Im}R_{00}.
    \label{eq:extracted_power}
\end{equation}
Here $\langle\cdot\rangle$ denotes a particle average in the driven state and the overbar a time average over one period.
For $\omega>0$, mechanical power can be extracted from modes with $\operatorname{Im}R_{00}<0$~\cite{Woo2026Trajectory}.

The diagonal propulsion-moment kernel $R_{11}$ governs directed particle transport in traveling motility waves~\cite{Maggi2018Currents,Merlitz2018Linear}.
For $\epsilon_v=a\cos(\mathbf q\cdot\mathbf r-\omega t)$ with $\omega>0$, the spatially averaged propulsion moment vanishes, and the net current arises from the spatial average of $\epsilon_v\delta m_\parallel$.
The mean particle velocity along $\hat{\mathbf q}$ is, to leading order,
\begin{equation}
    \overline{\langle\dot r_\parallel\rangle}
    =\frac{a^2q}{2}\operatorname{Im}R_{11},
    \label{eq:mean_drift}
\end{equation}
where $r_\parallel=\hat{\mathbf q}\cdot\mathbf r$.
Negative and positive values of $\operatorname{Im}R_{11}$ correspond to transport against and along the wave, respectively.

For $\operatorname{Im}R_{01}<0$, the in-phase density response favors regions of reduced motility and, by reciprocity, the in-phase propulsion-moment response opposes the applied force.
For $D_t=0$, the negative response at low frequencies recovers the static relations in Eq.~\eqref{eq:static_responses}.

Particle conservation relates these response channels through the linearized continuity equation,
\begin{equation}
    (\omega+iD_tq^2)\delta\rho_{\mathbf q}(\omega)=q(\delta m_{\parallel,\mathbf q}(\omega)+\mu\rho_0f_{\parallel,\mathbf q}(\omega)).
    \label{eq:continuity_linear}
\end{equation}
Substituting Eq.~\eqref{eq:response_matrix} gives $qR_{10}=(\omega+iD_tq^2)R_{00}-i$ and $qR_{11}=(\omega+iD_tq^2)R_{01}$, which, together with reciprocity, yield
\begin{equation}
    \begin{aligned}
        q^2\operatorname{Im}R_{11}
        ={}&(\omega^2-D_t^2q^4)\operatorname{Im}R_{00}\\
        &+2D_tq^2\omega\operatorname{Re}R_{00}-\omega.
    \end{aligned}
    \label{eq:power_transport}
\end{equation}
The term proportional to $\operatorname{Re}R_{00}$ in Eq.~\eqref{eq:power_transport} reflects spontaneous density fluctuations, as discussed below.
For $D_t=0$, this relation reduces to $q^2\operatorname{Im}R_{11}=\omega(\omega\operatorname{Im}R_{00}-1)$.
In this limit, modes capable of supplying mechanical power necessarily induce backward particle transport under motility modulation [Fig.~\ref{fig:structure}(c)].

\textit{Connection to fluctuation--dissipation relations. ---}
For an ideal bath, the spontaneous density and propulsion-moment fluctuation spectra per particle are given by the Fourier transforms $S_{ab}(\mathbf q,\omega)=\int_{-\infty}^{\infty}dt\,e^{i\omega t}C_{ab}(\mathbf q,t)$.
Using $C_{ab}(\mathbf q,-t)=C_{ba}^*(\mathbf q,t)$ and reciprocity gives
\begin{equation}
    S_{ab}=R_{ab}+R_{ba}^*=2\operatorname{Re}R_{ab}.
    \label{eq:fluctuation_spectra}
\end{equation}
The density--propulsion cross spectrum is therefore real.

The crossed kernels also quantify the violation of the equilibrium fluctuation--dissipation theorem (FDT).
For thermal translational diffusion, $D_t=\mu k_BT>0$, the density susceptibility to an external potential $U$, defined by $\delta\rho_{\mathbf q}=-\chi_{\rho U}U_{\mathbf q}$, is $\chi_{\rho U}=\mu\rho_0q^2R_{00}$~\cite{Woo2026Trajectory}.
The equilibrium-FDT prediction evaluated with the same unperturbed density correlation is $\chi_{\rho U}^{\mathrm{FDT}}=\beta\rho_0(1+i\omega R_{00})$, with $\beta=(k_BT)^{-1}$~\cite{Kubo1966Fluctuation}.
Using the response matrix and reciprocity, we obtain
\begin{equation}
    \chi_{\rho U}-\chi_{\rho U}^{\mathrm{FDT}}
    =-i\beta q\rho_0 R_{01}
    =-i\beta q\rho_0 R_{10}.
    \label{eq:fdt_violation}
\end{equation}
Applying a potential $U$ together with a motility modulation $\epsilon_v=\beta U$ therefore yields $\delta\rho_{\mathbf q}=-\chi_{\rho U}^{\mathrm{FDT}}U_{\mathbf q}$, realizing an equilibrium-like fluctuation--response relation of the type established in Ref.~\cite{Chun2021Nonequilibrium} (SM~\cite{sm}, Sec.~V).

\begin{figure}[t]
\centering
\includegraphics[width=\columnwidth]{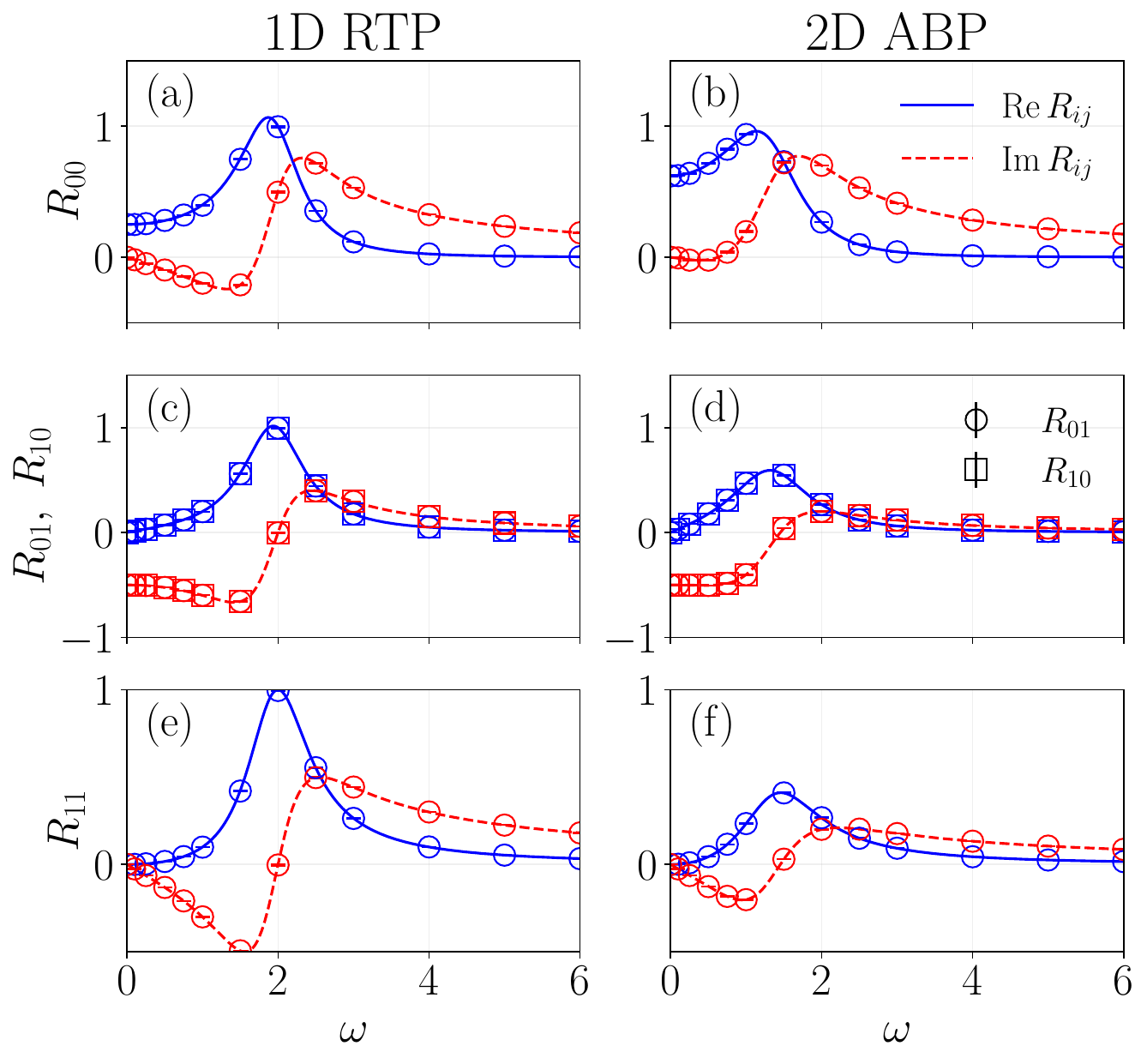}
\caption{\label{fig:responses}
Frequency-dependent density--propulsion response kernels for a one-dimensional RTP (left column) and a two-dimensional ABP (right column), at $q=2$, $D_t=0$, $v_0=\mu=\alpha=D_r=1$, and amplitudes $F=0.01$ (mechanical force) and $a=0.01$ (motility modulation). The rows show $R_{00}$, the two crossed kernels $R_{01}$ and $R_{10}$, and $R_{11}$, respectively. 
Solid and dashed curves are the real and imaginary parts of the exact theory, obtained from Eq.~\eqref{eq:complete_response} and the model-specific free-particle ISFs. 
Symbols are simulation measurements; in the crossed panels, circles and squares represent separate motility-modulation and mechanical-force protocols.}
\end{figure}

\textit{Dynamical responses in RTPs and ABPs. ---}
As representative examples, we consider one-dimensional RTPs and two-dimensional ABPs.
A one-dimensional RTP moves with velocity $\pm v_0$, with its propulsion direction redrawn at rate $\alpha$~\cite{Malakar2018Steady}.
A two-dimensional ABP moves at constant speed $v_0$ with an orientation undergoing rotational diffusion at rate $D_r$~\cite{Basu2018Active}.
Analytical results for the self-ISFs of RTPs and ABPs have been obtained in previous studies~\cite{Martens2012Probability,Kurzthaler2018Probing,Cerdin2026Countoscope}.
We evaluate the complete response matrices from the corresponding free-particle ISFs using Eq.~\eqref{eq:complete_response} (SM~\cite{sm}, Sec.~III).
Simulations driven separately by mechanical forcing and motility modulation agree with the exact predictions in all four response channels [Fig.~\ref{fig:responses}].
The wave-vector-dependent responses and numerical details are provided in Secs.~VI and VII of the SM~\cite{sm}, respectively.

\textit{Discussion. ---}
The reciprocity found here originates from stationarity of the propulsion process and the dual role of the propulsion velocity in particle displacement and in the motility perturbation source.
It illustrates how exact reciprocal relations can emerge far from equilibrium without microscopic reversibility.
For the perturbations considered here, the resulting response framework applies in arbitrary spatial dimensions, irrespective of the microscopic origin or Markovianity of the stationary propulsion process.

Establishing relations between different types of responses away from equilibrium is a longstanding problem in nonequilibrium response theory~\cite{Baiesi2013Update}.
Reciprocal relations have been identified for selected transport coefficients and dynamical responses~\cite{Gabrielli1996Onsager,Wang2022Numerical,Kasuga2023Nonintegral}, while recent studies have revealed exact relations among responses in Markov networks~\cite{Harunari2024Mutual,Aslyamov2024General,Bebon2026Mutual,Yang2026Principled}.
Our results identify the self-intermediate scattering function as a common basis for predicting responses to distinct physical perturbations in continuous space.
Mechanical power transfer and motility-induced particle transport can thus be predicted from unperturbed particle trajectories and related to one another without solving the driven dynamics separately.

Interparticle interactions can modify particle displacements, propulsion dynamics, and perturbation sources. 
The exact relations established here for ideal active baths provide a reference for investigating how collective dynamics modify dynamical reciprocity and the connection between mechanical and motility responses in systems with steric interactions~\cite{Fily2012Athermal}, density-dependent motility~\cite{Tailleur2008Statistical,Cates2015Motility}, orientational alignment~\cite{Vicsek1995Novel,Chate2020Dry}, chemical interactions~\cite{Saha2014Clusters,Kwon2025Phase} or hydrodynamic interactions~\cite{Zottl2014Hydrodynamics,Zottl2023Modeling}.

\begin{acknowledgments}
We used ChatGPT (OpenAI, GPT-6) as an interactive aid for exploratory scientific discussions, manuscript preparation, and analytical and numerical work. 
We directed its use and critically reviewed and verified its outputs.
\end{acknowledgments}

\bibliography{references}
\end{document}

\title{Supplemental Material for ``Dynamical Reciprocity Links Mechanical and Motility Responses in Ideal Active Baths''}

\maketitle
%\tableofcontents
\section{Kubo--Agarwal response for Markovian propulsion}

The Fokker--Planck equation corresponding to the particle dynamics is
\begin{align}
    \partial_t P
    ={}&-\nabla\cdot\left\{\left[(1+\epsilon_v)\mathbf u(s)+\mu\mathbf f\right]P\right\}
    \nonumber\\
    &+D_t\nabla^2P+\mathcal L_sP.
    \label{eq:sm_fp}
\end{align}
For a weak time-dependent perturbation $\mathcal L_1(t)$ of the unperturbed forward generator $\mathcal L_0=-\mathbf u(s)\cdot\nabla+D_t\nabla^2+\mathcal L_s$, linearization around $P_0$ gives $(\partial_t-\mathcal L_0)\delta P=\mathcal L_1(t)P_0$.
Its causal solution is
\begin{equation}
    \delta P(t)=\int_{-\infty}^t dt'\,e^{(t-t')\mathcal L_0}\mathcal L_1(t')P_0.
    \label{eq:sm_linear_solution}
\end{equation}
The Kubo--Agarwal response of an observable $A$ is given by $\int d^dr\,ds\,A\,\delta P(t)$~\cite{Agarwal1972Fluctuation,Baiesi2013Update}.

For mechanical forcing and motility modulation, we define the time-domain response matrix $\mathbf C(\mathbf q,t)$ at nonzero wave vector by
\begin{align}
    \begin{pmatrix}
        \delta\rho_{\mathbf q}(t)\\
        \delta m_{\parallel,\mathbf q}(t)
    \end{pmatrix}
    =&-iq\rho_0\int_{-\infty}^t dt'\,\mathbf C(\mathbf q,t-t')
    \begin{pmatrix}
        \mu f_{\parallel,\mathbf q}(t')\\
        \epsilon_{v,\mathbf q}(t')
    \end{pmatrix}.
    \label{eq:sm_response}
\end{align}
The observable responses are $\delta\rho_{\mathbf q}=\int ds\,w_0\delta P_{\mathbf q}$ and $\delta m_{\parallel,\mathbf q}=\int ds\,w_1\delta P_{\mathbf q}$, with $w_0(s)=1$ and $w_1(s)=u_\parallel(s)$.

For the homogeneous reference state $P_0=\rho_0\pi(s)$, the perturbation source is $\mathcal L_1(t)P_0=-\rho_0\pi(s)[\mu\nabla\cdot\mathbf f+\mathbf u(s)\cdot\nabla\epsilon_v]$.
Fourier transforming in space gives
\begin{align}
    [\mathcal L_1(t)P_0]_{\mathbf q}
    =-iq\rho_0\Big[\mu f_{\parallel,\mathbf q}(t)w_0\pi +\epsilon_{v,\mathbf q}(t)w_1\pi\Big].
\end{align}
The source weights thus coincide with the observable weights.
The Fourier-space generator is $\mathcal L_{\mathbf q}=\mathcal L_s-D_tq^2-iqu_\parallel$.
Projecting the spatial Fourier transform of Eq.~\eqref{eq:sm_linear_solution} onto $w_a(s)$ and comparing with Eq.~\eqref{eq:sm_response} gives
\begin{equation}
    C_{ab}(\mathbf q,t)=\int ds\,w_a(s)\left[e^{t\mathcal L_{\mathbf q}}(w_b\pi)\right](s).
\end{equation}

By spatial translation invariance, the integral kernel of $e^{t\mathcal L_0}$ can be written as $p_0(\mathbf r-\mathbf r',s,t\mid s')$, the unperturbed transition probability density from $(\mathbf r',s')$ to $(\mathbf r,s)$ in time $t$.
For the source mode $e^{i\mathbf q\cdot\mathbf r'}w_b(s')\pi(s')$, the identity $e^{i\mathbf q\cdot\mathbf r'}=e^{i\mathbf q\cdot\mathbf r}e^{-i\mathbf q\cdot\Delta\mathbf r}$ with $\Delta\mathbf r=\mathbf r-\mathbf r'$ gives the displacement phase.
Since $\pi(s')p_0(\Delta\mathbf r,s,t\mid s')$ is the joint probability density of the initial state, final state, and displacement in the unperturbed stationary ensemble, the response kernel becomes
\begin{align}
    C_{ab}(\mathbf q,t)
    ={}&\int ds\,ds'\,d^d\Delta r\,w_a(s)w_b(s')
    \nonumber\\
    &\times e^{-i\mathbf q\cdot\Delta\mathbf r}\pi(s')p_0(\Delta\mathbf r,s,t\mid s')
    \nonumber\\
    ={}&\left\langle w_a(s_t)w_b(s_0)e^{-i\mathbf q\cdot\Delta\mathbf r(t)}\right\rangle_0,
\end{align}
which is the trajectory representation of the main text.

Fourier transforming Eq.~\eqref{eq:sm_response} in time and introducing the time lag $\tau=t-t'\geq 0$ yields the frequency-domain response matrix elements,
\begin{align}
    R_{ab}(\mathbf q,\omega)
    &=\int_0^\infty d\tau\,e^{i\omega\tau}C_{ab}(\mathbf q,\tau)
    \nonumber\\
    &=\int ds\,w_a(s)\left[(-i\omega-\mathcal L_{\mathbf q})^{-1}(w_b\pi)\right](s).
\end{align}

\section{Extension to non-Markovian propulsion}

The trajectory representation of the response kernels also holds for stationary propulsion processes with memory, provided the perturbations do not alter the propulsion process itself.
For a given propulsion trajectory $\{s_\tau\}$, let $\varrho(\mathbf r,t)$ denote the particle density conditioned on that trajectory, with the independent translational noise averaged out.
Once the propulsion trajectory is fixed, $\mathbf u(s_t)$ acts as a prescribed time-dependent drift.
The conditional density therefore evolves according to
\begin{equation}
    \partial_t\varrho
    =-\nabla\cdot
    \left\{
    \big[(1+\epsilon_v)\mathbf u(s_t)+\mu\mathbf f\big]\varrho
    \right\}
    +D_t\nabla^2\varrho.
\end{equation}
In the absence of perturbations, a spatially uniform density remains uniform for each propulsion trajectory.
The full particle density is $\rho(\mathbf r,t)=\langle\varrho(\mathbf r,t)\rangle_0$, where the average is over stationary propulsion trajectories.

Linearizing the conditional density equation around $\rho_0$ and Fourier transforming in space gives
\begin{equation}
\begin{aligned}
    (\partial_t+D_tq^2+&iqu_\parallel(s_t))
    \delta\varrho_{\mathbf q}(t)
    = \\&
    -iq\rho_0\big[\mu f_{\parallel,\mathbf q}(t)
    +\epsilon_{v,\mathbf q}(t)u_\parallel(s_t)\big].
\end{aligned}
\end{equation}
The causal solution is
\begin{equation}
\begin{aligned}
    \delta\varrho_{\mathbf q}(t)
    ={}&-iq\rho_0\int_{-\infty}^{t}dt'\,
    g_{\mathbf q}(t,t')\\
    &\times\big[
    \mu f_{\parallel,\mathbf q}(t')
    +\epsilon_{v,\mathbf q}(t')u_\parallel(s_{t'})
    \big],
\end{aligned}
\end{equation}
where the conditional propagator is
\begin{equation}
    g_{\mathbf q}(t,t')
    =\exp\left[
    -D_tq^2(t-t')
    -iq\int_{t'}^t d\tau\,u_\parallel(s_\tau)
    \right].
\end{equation}
Averaging $w_a(s_t)\delta\varrho_{\mathbf q}(t)$
over the stationary propulsion trajectories yields the response kernels
\begin{equation}
\begin{aligned}
    C_{ab}(\mathbf q,t-t')
    &=\left\langle
    w_a(s_t)g_{\mathbf q}(t,t')w_b(s_{t'})
    \right\rangle_0\\
    &=\left\langle
    w_a(s_t)w_b(s_{t'})
    e^{-i\mathbf q\cdot\Delta\mathbf r(t',t)}
    \right\rangle_0,
\end{aligned}
\end{equation}
where $\Delta\mathbf r(t',t)$ is the unperturbed displacement including translational diffusion.
By stationarity, this expression depends only on the time difference $t-t'$ and coincides with the trajectory representation of the main text.
The endpoint identities and the complete response matrix then follow as before.

\section{Free-particle dynamics of RTPs and ABPs}
\label{sec:sm_free_dynamics}

We use $|\pi\rangle$ for the stationary distribution and $\langle 1|$ for integration over the internal states.
The one-sided transform of the free-particle self-ISF can be written as
\begin{equation}
    \mathcal G(\mathbf q,\omega)
    =\left\langle 1\left|(-i\omega-\mathcal L_{\mathbf q})^{-1}\right|\pi\right\rangle.
\end{equation}
\subsection{One-dimensional run-and-tumble particles}
\label{subsec:sm_rtp}

For a one-dimensional RTP~\cite{Martens2012Probability,Malakar2018Steady,Solon2015Active}, let $s=\pm1$, $u(s)=sv_0$, and let the propulsion sign be independently redrawn with equal probabilities at rate $\alpha$.
In the basis $(s=+1,s=-1)$, the stationary distribution and Fourier generator are
\begin{equation}
\begin{aligned}
    |\pi\rangle&=\frac12\begin{pmatrix}1\\1\end{pmatrix}, \qquad
    \mathcal L_q&=
    \begin{pmatrix}
        \Lambda_-& \alpha/2\\
        \alpha/2 & \Lambda_+
    \end{pmatrix},
\end{aligned}  \label{eq:sm_rtp_generator}
\end{equation}
with $\Lambda_\pm=-D_tq^2-\alpha/2\pm iqv_0$.
Inverting $-i\omega-\mathcal L_q$ gives
\begin{equation}
    \mathcal G_{\mathrm{RTP}}(q,\omega)
    =\frac{\sigma_q+\alpha}{\Delta(q,\omega)},    
    \label{eq:sm_rtp_G}
\end{equation}
where $\Delta(q,\omega)=\sigma_q(\sigma_q+\alpha)+q^2v_0^2.$
Substitution into the general response matrix yields the explicit result
\begin{equation}
    \mathbf R_{\mathrm{RTP}}(q,\omega)
    =\frac{1}{\Delta(q,\omega)}
    \begin{pmatrix}
        \sigma_q+\alpha & -iqv_0^2\\
        -iqv_0^2 & \sigma_qv_0^2
    \end{pmatrix}.
    \label{eq:sm_rtp_matrix}
\end{equation}

\subsection{Two-dimensional active Brownian particles}
\label{subsec:sm_abp}

For a two-dimensional ABP~\cite{Basu2018Active}, write $\mathbf u(\theta)=v_0(\cos\theta,\sin\theta)$ and $\mathcal L_s=D_r\partial_\theta^2$, with $\pi(\theta)=1/(2\pi)$.
By rotational invariance we choose $\mathbf q=q\hat{\mathbf x}$, so that
\begin{equation}
    \mathcal L_q=D_r\partial_\theta^2-D_tq^2-iqv_0\cos\theta.
    \label{eq:sm_abp_generator}
\end{equation}
Related spectral approaches to free-ABP displacement statistics have been developed and tested experimentally~\cite{Kurzthaler2018Probing}.
The matrix elements relevant to the density and longitudinal propulsion moment belong to the cosine sector with orthonormal basis $\psi_0=1$ and $\psi_\ell=\sqrt2\cos(\ell\theta)$ for $\ell\geq1$, under the measure $d\theta/(2\pi)$.
In this basis, the representation $\mathsf A$ of $-\mathcal L_q$ is tridiagonal,
\begin{align}
    \mathsf A_{\ell\ell}&=D_tq^2+\ell^2D_r,\\
    \mathsf A_{\ell,\ell+1}&=\mathsf A_{\ell+1,\ell}=iqv_0c_\ell,
    \label{eq:sm_abp_tridiagonal}
\end{align}
where $c_0=1/ \sqrt2$ and $c_{\ell\geq1}=1/2.$
Consequently, the self-ISF and its one-sided transform are
\begin{equation}
\begin{aligned}
    \Phi_0^{\mathrm{ABP}}(q,t)=&[e^{-t\mathsf A}]_{00},  \\
    \mathcal G_{\mathrm{ABP}}(q,\omega)
    =&[(-i\omega\mathsf I+\mathsf A)^{-1}]_{00}.    
\end{aligned}  \label{eq:sm_abp_matrix_element}
\end{equation}
Schur complementation of the tridiagonal matrix gives the continued fraction
\begin{align}
    \mathcal G_{\mathrm{ABP}}(q,\omega)&=\frac{1}{F_0},
    \nonumber\\
    F_\ell&=\sigma_q+\ell^2D_r+\frac{q^2v_0^2c_\ell^2}{F_{\ell+1}},
    \label{eq:sm_abp_cf}
\end{align}
where $\ell\geq0.$
For numerical evaluation, we truncate the continued fraction at $\ell_{\max}=128$, setting $F_{\ell_{\max}}=\sigma_q+\ell_{\max}^2D_r$, and evaluate the recursion backward to $\ell=0$.
The response matrix is obtained by substituting $\mathcal G_{\mathrm{ABP}}$ into the general expression in the main text.
Related operator-based spectral methods have also been developed for confined ABPs~\cite{Caraglio2022Analytic}, while complementary evaluations of RTP and ABP self-ISFs have been reported recently~\cite{Cerdin2026Countoscope}.

\section{Polar-field perturbations}
\label{sec:sm_polar_fields}

Let a weak longitudinal polar field $h_\parallel(\mathbf r,t)$ perturb the internal forward generator according to $\mathcal L_s\mapsto\mathcal L_s+h_\parallel\mathcal M_\parallel$.
For a coupling satisfying
\begin{equation}
    \mathcal M_\parallel\pi=\kappa_pu_\parallel\pi,
    \label{eq:sm_matching_condition}
\end{equation}
the Fourier-space source is $\rho_0\kappa_ph_{\parallel,\mathbf q}u_\parallel\pi$, whereas motility modulation produces $-iq\rho_0\epsilon_{v,\mathbf q}u_\parallel\pi$.
Matching $\kappa_ph_{\parallel,\mathbf q}=-iq\epsilon_{v,\mathbf q}$ therefore yields identical linear density and propulsion-moment responses. In real space, the corresponding longitudinal polar field is $\mathbf h=-\kappa_p^{-1}\nabla\epsilon_v$.

\subsection{Biased velocity resets for RTPs}
\label{subsec:sm_reset_bias}

For complete-reset RTP dynamics in $d$ dimensions, let $\mathbf u=v_0\mathbf n$ with $\mathbf n\in S^{d-1}$ and uniform reference density $\pi(\mathbf n)$. Let $n_\parallel=\hat{\mathbf q}\cdot\mathbf n$.
A dimensionless longitudinal bias changes the distribution of directions selected at a reset according to $\pi(\mathbf n)[1+h_\parallel n_\parallel]$, without changing the total reset rate $\alpha$.
The corresponding generator acting on an orientational distribution $p(\mathbf n)$ is
\begin{equation}
    \mathcal L_s(h_\parallel)p(\mathbf n)
    =\alpha\pi(\mathbf n)[1+h_\parallel n_\parallel]
    \int_{S^{d-1}}d\mathbf n'\,p(\mathbf n')
    -\alpha p(\mathbf n).
    \label{eq:sm_reset_generator}
\end{equation}
At $h_\parallel=0$, the first-order perturbation satisfies
\begin{equation}
    \mathcal M_\parallel\pi
    =\alpha n_\parallel\pi
    =\frac{\alpha}{v_0}u_\parallel\pi,
    \qquad \kappa_p^{\mathrm{RTP}}=\frac{\alpha}{v_0}.
    \label{eq:sm_reset_source}
\end{equation}
In one dimension this prescription gives the reset probabilities $(1\pm h_\parallel)/2$ for the two propulsion directions.

\subsection{Orientational torque for ABPs}
\label{subsec:sm_abp_alignment}

For ABPs in $d$ dimensions~\cite{Hancock2015Effect}, the unperturbed angular generator is $\mathcal L_s=D_r\nabla_S^2$, where $\nabla_S$ is the gradient on the unit sphere and $\pi$ is uniform on $S^{d-1}$.
Choose the dimensionless alignment field so that its induced tangential drift on the unit orientation vector is $D_rh_\parallel(\mathbf I-\mathbf n\mathbf n^{\mathsf T})\hat{\mathbf q}$.
Its linear contribution to the forward generator is
\begin{equation}
    h_\parallel\mathcal M_\parallel p
    =-D_rh_\parallel\nabla_S\cdot
    \left[(\mathbf I-\mathbf n\mathbf n^{\mathsf T})\hat{\mathbf q}\,p\right].
    \label{eq:sm_abp_alignment_operator}
\end{equation}
Using $\nabla_S n_\parallel=(\mathbf I-\mathbf n\mathbf n^{\mathsf T})\hat{\mathbf q}$ and $\nabla_S^2n_\parallel=-(d-1)n_\parallel$, its action on the stationary distribution is
\begin{equation}
    \mathcal M_\parallel\pi
    =(d-1)D_rn_\parallel\pi
    =\frac{(d-1)D_r}{v_0}u_\parallel\pi,
    \label{eq:sm_abp_alignment_source}
\end{equation}
where $\kappa_p^{\mathrm{ABP}}=(d-1)D_r/v_0$.

\section{Connection to the equilibrium fluctuation--dissipation relation}
\label{sec:sm_fdt}

For thermal translational diffusion, the actual density susceptibility in the main text is $\chi_{\rho U}=\mu\rho_0q^2R_{00}$.
For independent particles, the unperturbed density correlation per unit volume at nonzero $q$ is $\rho_0\Phi_0(\mathbf q,t)$.
Evaluating the equilibrium-FDT prediction~\cite{Kubo1966Fluctuation} with this correlation gives
\begin{align}
    \chi_{\rho U}^{\mathrm{FDT}}(\mathbf q,\omega)
    &=-\beta\rho_0\int_0^\infty dt\,e^{i\omega t}\partial_t\Phi_0(\mathbf q,t)
    \nonumber\\
    &=\beta\rho_0\left[1+i\omega R_{00}(\mathbf q,\omega)\right].
    \label{eq:sm_fdt_comparator}
\end{align}
Using $D_t=\mu/\beta$, the difference between the two susceptibilities is
\begin{align}
    \chi_{\rho U}-\chi_{\rho U}^{\mathrm{FDT}}
    &=\beta\rho_0(\sigma_q R_{00}-1)
    \nonumber\\
    &=-i\beta q\rho_0R_{01}
    =-i\beta q\rho_0R_{10}.
    \label{eq:sm_fdt_difference}
\end{align}

For Markovian propulsion, the equilibrium-like response can also be obtained through the perturbation construction of Ref.~\cite{Chun2021Nonequilibrium}.
Let $Q(\mathbf r)$ be a spatial function and $\lambda(t)$ a weak time-dependent amplitude, and consider the combined perturbation
\begin{equation}
\begin{aligned}
    \epsilon_v(\mathbf r,t)&=-\lambda(t)Q(\mathbf r),
    \\
    \mathbf f(\mathbf r,t)&=\frac{D_t}{\mu}\lambda(t)\nabla Q(\mathbf r).    
\end{aligned} \label{eq:sm_combined_fields}
\end{equation}
Its first-order source is
\begin{align}
    (\delta\mathcal L_{\lambda}P_0)(\mathbf r,s)
    &=\lambda(t)P_0\left[\mathbf u(s)\cdot\nabla Q-D_t\nabla^2Q\right]
    \nonumber\\
    &=-\lambda(t)\mathcal L_0(QP_0),
    \label{eq:sm_special_source}
\end{align}
The Kubo--Agarwal kernel for this perturbation is therefore
\begin{equation}
    K_{A\lambda}(t)=-\partial_t\int d^dr\,ds\, A\,e^{t\mathcal L_0}(QP_0).
\end{equation}
The integral is the unperturbed $A(t)Q(0)$ correlation with initial positions and propulsion states weighted by $P_0$, in the same normalization as the observable response.
For the density, Eq.~\eqref{eq:sm_combined_fields} corresponds to $\epsilon_v=\beta U$ and yields $\delta\rho_{\mathbf q}=-\chi_{\rho U}^{\mathrm{FDT}}U_{\mathbf q}$.

\section{Wave-vector-dependent response spectra}
\label{sec:sm_qscan}

\begin{figure}
    \centering
    \includegraphics[width=0.99\columnwidth]{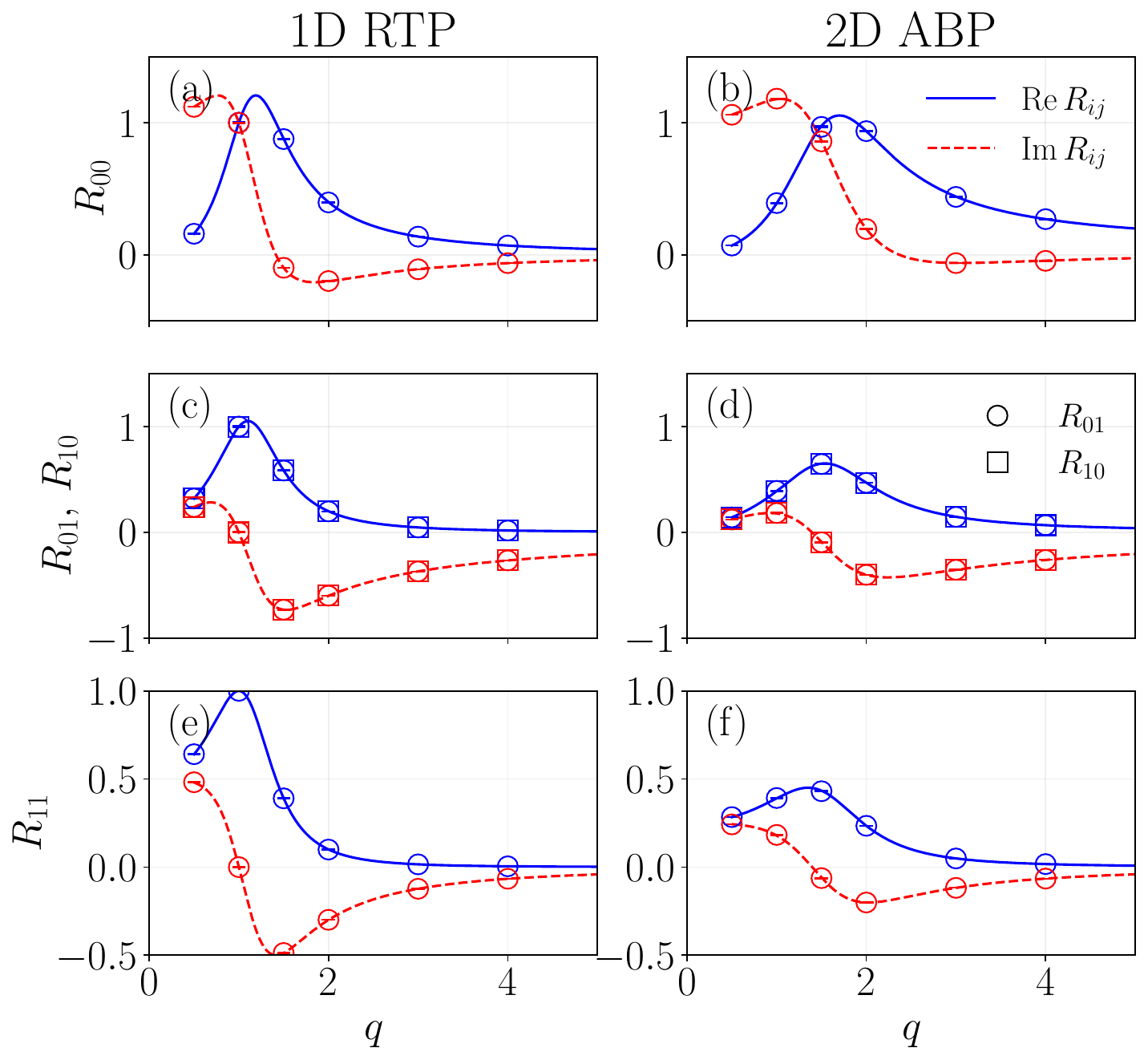}
    \caption{\label{fig:sm_qscan}Wave-vector-dependent density--propulsion response kernels of a one-dimensional RTP (left) and a two-dimensional ABP (right), at fixed $\omega=1$. The rows show $R_{00}$, the crossed kernels $R_{01}$ and $R_{10}$, and $R_{11}$, respectively. Solid blue and dashed orange curves denote the real and imaginary parts of the exact theory. Simulation symbols show the separate forced responses; circles and squares distinguish $R_{01}$ and $R_{10}$ in the middle row. All other parameters are the same as in Fig.~2 of the main text.}
\end{figure}

Figure~\ref{fig:sm_qscan} shows the dependence on wave number at fixed frequency $\omega=1$ for both models, complementing the frequency-dependent responses at $q=2$ shown in the main text.

\section{Numerical simulations and response extraction}
\label{sec:sm_numerics}

We simulate the two traveling-wave perturbations of the main text separately, using the phase variable $\vartheta=qx-\omega t$ with $\mathbf q=q\hat{\mathbf x}$.
The corresponding stochastic phase equations, with $W_t$ a Wiener process, are
\begin{equation}
\begin{aligned}
    d\vartheta&=\left[q\bigl(u_\parallel+\mu F\cos\vartheta\bigr)-\omega\right]dt+q\sqrt{2D_t}\,dW_t,\\
    d\vartheta&=\left[q u_\parallel\bigl(1+a\cos\vartheta\bigr)-\omega\right]dt+q\sqrt{2D_t}\,dW_t.
\end{aligned}
\label{eq:sm_numerical_phase}    
\end{equation}

For RTPs, $u_\parallel=s v_0$ with $s=\pm1$, whereas for ABPs, $u_\parallel=v_0\cos\theta$ with the orientational angle $\theta$ undergoing diffusion at rate $D_r$.
The phase drift is integrated using a Heun predictor--corrector method, with symmetric Strang splitting~\cite{Strang1968Construction} for the internal propulsion dynamics.
For RTPs, each half-step of duration $\Delta t/2$ changes the propulsion sign with probability $[1-\exp(-\alpha\Delta t/2)]/2$.
For ABPs, each rotational half-step adds an independent Gaussian increment with variance $D_r\Delta t$.

For both models, the data shown in the figures use $v_0=\mu=1$, $D_t=0$, and $\alpha=1$ (RTP) or $D_r=1$ (ABP), with $N=2^{17}$ trajectories, $\Delta t=0.01$, total duration $200$, and snapshots every ten integration steps.
The force and motility amplitudes are varied symmetrically as $F=\pm0.01$ and $a=\pm0.01$.
Initial phases are uniformly distributed, with equiprobable RTP propulsion states or uniformly distributed ABP orientations on $[0,2\pi)$.

At each snapshot, the ensemble averages of the complex density and propulsion Fourier weights are recorded as
\begin{equation}
\begin{aligned}
    Z_0(t)&=\frac{1}{N}\sum_{n=1}^{N}e^{-i\vartheta_n(t)},\\
    Z_1(t)&=\frac{1}{N}\sum_{n=1}^{N}u_{\parallel,n}(t)e^{-i\vartheta_n(t)}.    
\end{aligned}\label{eq:sm_complex_observables}
\end{equation}
These observables are the normalized density and longitudinal propulsion-moment Fourier modes measured in the frame of the imposed traveling wave.
Denote the measured values by $Z_j^{(f,\pm)}$ for force amplitudes $\pm F$ and $Z_j^{(v,\pm)}$ for motility amplitudes $\pm a$, where $j=0,1$ specifies the measured observable and $F,a>0$ denote the amplitude magnitudes.
The four response kernels are estimated with the symmetric differences
\begin{align}
    \widehat R_{j0}(q,\omega;t)
    &=\frac{i}{q\mu F}\left[Z_j^{(f,+)}(t)-Z_j^{(f,-)}(t)\right],\nonumber\\
    \widehat R_{j1}(q,\omega;t)
    &=\frac{i}{qa}\left[Z_j^{(v,+)}(t)-Z_j^{(v,-)}(t)\right].
    \label{eq:sm_response_estimator}
\end{align}
The positive-wave-vector Fourier amplitude of a cosine drive of magnitude $h$ is $h/2$, which fixes the normalization of the symmetric-difference estimators.

The initial interval $0\leq t<40$ is discarded to remove transients.
The remaining measurements are divided into 16 complete, nonoverlapping blocks of ten time units (100 snapshots each) for block-averaged error estimation.
The response estimators are first averaged within each block and then over the blocks.
Error bars represent one estimated standard error, calculated separately for the real and imaginary parts as the sample standard deviation of the 16 block means divided by $\sqrt{16}$.
Opposite-amplitude runs use matched stochastic realizations when forming the symmetric differences.

\FloatBarrier
\bibliography{references}